\documentclass[11pt]{article}
\usepackage[T1]{fontenc}
\usepackage{lmodern,amsmath,amssymb,amsthm}
\usepackage[paperwidth=7in,paperheight=10in,margin=0.82in]{geometry}
\usepackage[hidelinks]{hyperref}
\numberwithin{equation}{section}
\newtheorem{theorem}{Theorem}[section]

\newcommand{\R}{\mathbb{R}}
\title{Dissipativity Criterion for Moment Closure Systems of Kinetic Equations}
\author{Wen-An Yong\thanks{Department of Mathematical Sciences, Tsinghua University, Beijing 100084, China; and Beijing Institute of Mathematical Sciences and Applications, Beijing 101408, China (wayong@
tsinghua.edu.cn) }}

\date{}

\begin{document}
\maketitle

\begin{abstract}
For a kinetic equation satisfying an H-theorem, a fundamental question is how to assess whether its approximate models inherit the dissipation feature characterized by the H-theorem. The classical BGK model and two classes of discrete-velocity models all possess the dissipation property with explicit convex entropies. However, the entropy framework does not directly apply to non-conservative moment closure systems. We advocate using the structural stability condition proposed in 1992 by the author for hyperbolic relaxation systems as a criterion to assess the moment closures. The criterion is illustrated through its application to quadrature-based moment methods.
We show that the condition is invariant under diffeomorphic changes of unknown variables. Moreover, we point out that certain other entropy conditions in the literature seem unable to serve as such a criterion.
\end{abstract}

\section{Introduction}\label{sec:1}
 Kinetic equations connect the motion of individual particles to observable quantities such as density, momentum, and temperature. The Boltzmann equation gives a particularly important example for dilute gases. It describes how free transport and binary collisions change the distribution of molecular velocities, even when the gas is far from local equilibrium. Its collision invariants yield the macroscopic conservation laws, and its H-theorem explains how collisions drive a gas toward a local Maxwellian.

The kinetic description comes at a substantial computational cost. In three spatial dimensions, the distribution function depends on three position variables and three velocity variables, in addition to time. A direct deterministic discretization must therefore resolve a six-dimensional phase space. Even a tensor-product grid with $N$ points in each variable requires $N^6$ unknowns at each time level. The nonlinear collision operator introduces further integrations over the velocity of a collision partner and the scattering direction. Moreover, when the mean collision time is small compared with the macroscopic evolution time, collisions generate stiffness. High dimensionality, costly collision evaluation, and disparate scales together make direct numerical solution challenging.

Model reduction is consequently essential for making kinetic descriptions computationally practical.
Starting with Grad's moment approach \cite{grad}, such reductions have led to entropy-based hierarchies \cite{r3} and globally hyperbolic regularizations \cite{cai}, among many other closures. Their purpose is to retain the information needed for the phenomena of interest at a fraction of the cost of the full kinetic equation. The resulting savings, however, are meaningful only if the reduced dynamics remain faithful to the underlying physics.

The Boltzmann equation has several fundamental structural properties \cite{r1}. The distribution function is nonnegative; elastic collisions conserve mass, momentum, and energy; and the H-theorem expresses irreversible evolution through entropy production.
A faithful approximation or reduced model should preserve these properties.

This requirement is part of a broader principle of structure preservation. For Hamiltonian systems, symplectic integrators preserve the symplectic structure of the exact flow, a property central to their favorable long-time behavior \cite{FK, r6}. For multiscale problems, numerical schemes should respect the relevant limiting equations: asymptotic-preserving (AP) methods recover a consistent discretization of a limiting model without requiring resolution of the vanishing kinetic scale \cite{ap}, while asymptotically compatible (AC) methods ensure compatibility between discretization and a parameter limit, as exemplified by nonlocal-to-local limits \cite{ac}. For compressible fluid equations, numerical solutions should retain nonnegative density and temperature.
Positivity-preserving
numerical schemes enforce this admissibility under suitable time-step restrictions \cite{r9}. For the Boltzmann equation, the classical BGK approximation \cite{bgk}, the discrete-velocity models with reversible binary collisions \cite{r11}, and the discrete BGK models \cite{r13} all inherit the dissipation feature characterized by the H-theorem.
These examples show why an approximation should retain the structure that makes the original model physically and mathematically meaningful.

For other approximations of the Boltzmann equation or general kinetic equations, is there a criterion to assess whether they inherit the dissipation property?
We advocate using the structural stability condition proposed in \cite{thesis, proceedings} for hyperbolic relaxation systems as a criterion to assess whether an approximate model inherits the dissipation property. This condition guarantees the existence and stability of the zero-relaxation limit for initial value problems in the regime of smooth solutions \cite{thesis, jde}. It is satisfied by
many classical models in mathematical physics \cite{thesis, interesting},
reactive Euler equations \cite{r18, r19}, the regularized hyperbolic moment models \cite{di,cai} and so on.
Moreover, this stability condition will be shown in Section 4 to be invariant under diffeomorphic changes of unknown variables.

Could the entropy conditions in \cite{cll} or \cite{ret, ret2} provide an alternative dissipativity criterion? The counterexamples from \cite{habi} show that neither seems appropriate. The first allows persistent oscillations away from equilibrium. In the second example, the non-equilibrium variables decay to zero, but the decay can be arbitrarily slow. These behaviors differ substantially from that of the kinetic equation \cite{decay}.
In addition, we note that entropy frameworks do not directly apply to non-conservative moment closure systems.

This article is organized as follows. Section~\ref{sec:2} reviews the Boltzmann equation and its H-theorem. Section~\ref{sec:3} is devoted to the BGK and discrete-velocity kinetic models. Section~\ref{sec:4} states the structural stability condition and shows its invariance.  In Section~\ref{sec:5}, the structural stability condition is applied to quadrature-based moment methods.
Counterexamples are presented in Section 6 to comment on two existing entropy conditions. Section~\ref{sec:7} concludes.

\section{The Boltzmann equation}\label{sec:2}
Let $f=f(x,t,\xi)$ denote the particle distribution, with $x,\xi\in\R^3$ and $t\geq0$. The Boltzmann equation is \cite{r1}
\begin{equation}\label{eq:2.1}
\partial_t f+\xi\cdot\nabla_x f=Q_B(f)
\end{equation}
with
\[
Q_B(f)=\int_{\R^3\times S^2} B(\xi,\xi',\omega)(f_* f_*'-f f')\,d\xi'\,d\omega.
\]
Here the dot ``$\cdot$'' between two vectors means the scalar product, $f'=f(x, t, \xi'), f_*=f(x, t, \xi_*)$, and $f_*'=f(x, t, \xi_*')$
with
\[
\xi_* = \xi - \omega\cdot(\xi-\xi')\omega, \qquad \xi_*' = \xi' + \omega\cdot(\xi-\xi')\omega,
\]
$B(\xi,\xi',\omega)\ge 0$ is the collision kernel, and $d\omega$ is the normalized measure on the unit sphere $S^2\ni\omega$.

By the definitions of $\xi_*$ and $\xi_*'$, it is direct to verify the microscopic conservation laws of momentum and energy:
\begin{align*}\label{eq:2.2}
\xi+\xi' =\xi_*+\xi_*',\qquad
|\xi|^2+|\xi'|^2 = |\xi_*|^2+|\xi_*'|^2.
\end{align*}
The collision kernel is symmetric in the sense
\begin{equation*}\label{eq:2.3}
B(\xi,\xi',\omega)=B(\xi',\xi,\omega)=B(\xi_*,\xi_*',\omega),
\end{equation*}
reflecting the micro-reversibility of collisions and indistinguishability of particles. These symmetries imply the celebrated identity
\begin{align*}\label{eq:2.4}
&4\int_{\R^3}\phi(\xi)Q_B(f)\,d\xi\\[4mm]
\equiv&\int
%_{\R^3\times\R^3\times S^2}
[\phi(\xi)+ \phi(\xi')-\phi(\xi_*)-\phi(\xi'_*)]B(\xi,\xi',\omega)(f_* f_*'-f f')\,d\xi'\,d\omega\,d\xi
\end{align*}
for any continuous function $\phi=\phi(\xi)$.

Set
\[
m(\xi)=\big(1,\xi^T,\tfrac12|\xi|^2\big)^T\in \R^5,
\]
where the superscript $T$ denotes the transpose. From the identity and the micro-conservation laws, it follows immediately that
\begin{equation}\label{eq:2.5}
\int_{\R^3}m(\xi)Q_B(f)\,d\xi\equiv0.
\end{equation}
Define
\[
\rho=\int_{\R^3} f\,d\xi,\qquad \rho v=\int_{\R^3}\xi f\,d\xi,\qquad E=\tfrac12\int_{\R^3}|\xi|^2 f\,d\xi.
\]
Multiplication of \eqref{eq:2.1} by $m(\xi)$ and integration over $\xi\in\R^3$ yield the conservation laws for mass ($\rho$), momentum ($\rho v$), and energy ($E$). Their fluxes involve additional moments, which is precisely where closure becomes necessary.

The identity also implies dissipation. For positive distributions $f$, we have
\begin{equation*}
4\int_{\R^3}Q_B(f)\ln f\,d\xi\equiv\int[\ln ff'-\ln f_*f'_*]B(\xi,\xi',\omega)(f_* f_*'-f f')\,d\xi'\,d\omega\,d\xi\leq0.
\end{equation*}
Consequently, with periodic spatial conditions or sufficient decay at infinity, we have
\begin{equation*}\label{eq:2.6}
\frac{d}{dt}H(f)\equiv\frac{d}{dt}\iint(f\ln f-f)\,d\xi\,dx=\int_{\R^3}Q_B(f)\ln f\,d\xi\,dx\leq0.
\end{equation*}
This is the well-known H-theorem. A standard account of these kinetic structures can be found in \cite{r1}.

\section{Dissipative kinetic approximations}\label{sec:3}
\subsection{The BGK model}
In the BGK (Bhatnagar--Gross--Krook, \cite{bgk}) model, the collision source $Q_B(f)$ in the Boltzmann equation is replaced with relaxation explicitly toward a local Maxwellian:
\begin{equation}\label{eq:3.1}
\partial_t f+\xi\cdot\nabla_x f=\frac{f_M-f}{\epsilon}.
\end{equation}
Here $\epsilon>0$ is proportional to the Knudsen number and
\[
 f_M=\frac{\rho}{(2\pi T)^{3/2}}\exp\!\left(-\frac{|\xi-v|^2}{2T}\right),
\]
where
\[
\rho=\int_{\R^3} f\,d\xi,\qquad \rho v=\int_{\R^3}\xi f\,d\xi,\qquad 3\rho T=\int_{\R^3}|\xi-v|^2 f\,d\xi.
\]
The parameters $\rho, v, T$ are chosen so that $f_M$ and $f$ have identical mass, momentum, and energy. Consequently, the relaxation source also satisfies \eqref{eq:2.5}.

Entropy dissipation follows from a short calculation that reveals the mechanism behind the construction. Since $\ln f_M$ is a scalar product of $ m(\xi)$ with a $\xi$-independent vector, we have
\[
\int_{\R^3}(f_M-f)\ln f_M\,d\xi=0
\]
and therefore
\[
\int_{\R^3}(f_M-f)\ln f\,d\xi=\int_{\R^3}(f_M-f)(\ln f-\ln f_M)\,d\xi\leq0.
\]
Consequently, the BGK model retains both the conservation laws and the H-theorem perfectly.

\subsection{Discrete-velocity BGK models}

In the BGK model, the velocity $\xi$ varies over the whole space $\R^3$. Referring to early discrete-velocity-kinetic models \cite{r11}, Mieussens introduced discrete-velocity BGK models \cite{r13}
\begin{equation*}\label{eq:3.2}
\partial_t f_k+\xi_k\cdot\nabla_x f_k=\frac{E_k(f)-f_k}{\epsilon},\qquad k=1,\ldots,n.
\end{equation*}
Here $f_k=f_k(x, t)$ denotes the particle distribution with the constant velocity $\xi_k\in\R^3$ at time $t$ and position $x$, the $\xi_k$'s are prescribed,
$f=(f_1, f_2, \cdots, f_n)$, and the equilibrium $(E_1(f), E_2(f), \cdots, E_n(f))$ minimizes the H-function
\[
\tilde H(g)=\sum_{k=1}^n g_k(\ln g_k-1)
\]
subject to $g_k\geq0$ and the moment constraints
\[
\sum_{k=1}^n m(\xi_k)g_k=u :=\sum_{k=1}^n m(\xi_k)f_k.
\]
Assume $\operatorname{span}\{m(\xi_k)\}=\R^5$ and the $f_k$'s are positive. It was shown in \cite{r13} that the minimization problem has a unique solution $E_k=\exp(a(u)\cdot m(\xi_k))$ with $a(u)\in\R^5$.

The moment constraints give $\sum_k m(\xi_k)(E_k-f_k)=0$, and thus
\[
\sum_k(E_k-f_k)\ln f_k=\sum_k(E_k-f_k)(\ln f_k-\ln E_k)\leq0.
\]
Consequently, both the conservation laws and a discrete H-theorem are retained.

\subsection{Discrete-velocity models with binary collisions}
The aforementioned early discrete-velocity-kinetic models are \cite{r11}
\[
\partial_t f_k+\xi_k\cdot\nabla_x f_k=Q_k(f),\qquad k=1,\ldots,n,
\]
with
\[
Q_k(f) = \sum_{ijl} (A_{ij}^{kl}f_if_j - A_{kl}^{ij}f_kf_l),
\]
where the summation is taken over all $i, j, l\in\{1,2,\ldots,n\}$, and the non-negative coefficients $A_{ij}^{kl}$ satisfy
 \[
 A_{ij}^{kl}=A_{kl}^{ij}=A_{lk}^{ij},
 \]
 which is analogous to the symmetry of the collision kernel in the Boltzmann equation.

 In the state space where the $f_k$'s are all positive, the strict convex function
 \[
 \tilde H(f) = \sum_{k=1}^nf_k(\ln f_k-1)
 \]
was shown in \cite{interesting} to be an entropy for the discrete-velocity model. Moreover, the model respects the Conservation-dissipation Principle introduced therein and thus the structural stability condition to be discussed in the next section.

\section{The structural stability condition}\label{sec:4}
A general moment closure system can be expressed as
\begin{equation}\label{eq:4.1}
\partial_t U+\sum_{j=1}^d A_j(U)\partial_{x_j}U=\frac{Q(U)}{\epsilon},
\end{equation}
where $U\in G\subset\R^n$ with $G$ the state space. This quasi-linear form covers the balance laws where the $n\times n$-matrix $A_j(U)$ is the Jacobian $F_{jU}(U)$ of a certain $n$-vector-valued function $F_j(U)$. Here and below, the subscript $U$ denotes the partial derivative with respect to $U$. For three-dimensional gas dynamics, the first five components of $U$ are usually the conserved moments, and the corresponding components of $Q(U)$ vanish.

As $\epsilon$ goes to zero, the solutions approach formally to the equilibrium manifold
\[
\mathcal E=\{U\in G:Q(U)=0\}.
\]
To justify this zero-relaxation limit, the following structural stability condition was proposed in \cite{thesis}, which comprises the following three requirements.

\begin{itemize}
\item[(i).] There are an invertible $n\times n$-matrix $P=P(U)$ and an invertible $r\times r$-matrix $S=S(U)$, defined on $\mathcal E$, such that
$$
P(U) Q_U(U) =\begin{pmatrix}0&0\\0&S(U)\end{pmatrix}P(U).
$$

\item[(ii).] There is a symmetric positive definite matrix $A_0(U)$, defined in $G$, satisfying
$$
A_0(U) A_j(U)=A_j^T(U) A_0(U),\qquad j=1,\ldots,d.
$$

\item[(iii).] On $\mathcal E$ the coupling inequality
$$
A_0(U)Q_U(U)+Q_U^T(U) A_0(U)\leq-P^T\begin{pmatrix}0&0\\0&I_r\end{pmatrix}P
$$
holds in the sense of quadratic forms.
\end{itemize}

Remark that Requirement (i) is one of Tikhonov's conditions \cite{Tikhonov} for ordinary differential equations with stiff source terms. By (ii) the system (\ref{eq:4.1}) is symmetrizably hyperbolic in the sense of Friedrichs \cite{Friedrichs}. And the coupling inequality in (iii) was introduced firstly in \cite{thesis} to integrate (i) and (ii).

A linearized energy calculation makes the meaning of the stability condition transparent. Freeze the coefficients at a constant equilibrium $\bar U$, and let $z=z(x, t)$ satisfy the resulting linearized equations. For periodic or sufficiently decaying $z$,
$$
\frac{d}{dt}\int z^TA_0z\,dx\leq-\frac{1}{\epsilon}\int |(Pz)_{\mathrm{rel}}|^2\,dx,
$$
where $(Pz)_{\mathrm{rel}}$ consists of the last $r$ components of $Pz$. By this estimate, the transport contributes no interior energy production and the source controls the relaxing variables $(Pz)_{\mathrm{rel}}$. The estimate does not assert damping of conserved components.

The structural stability condition guarantees the existence and stability of the zero-relaxation limit \cite{thesis, proceedings, jde} in the regime of smooth solutions for initial value problems. It is implied by the Entropy Inequality \cite{global} and the Conservation-dissipation Principle \cite{interesting}, which are respected by many classical equations in mathematical physics. The condition was also verified in \cite{di} for the globally hyperbolic moment systems.

We end this section with the following intrinsic property of the structural stability condition.
Let $U = \Phi(V)$ be a diffeomorphism and $U=U(x, t)$ a smooth solution to the $U$-system (\ref{eq:4.1}). Then $V=\Phi^{-1}(U(x, t))$ satisfies
\begin{equation}\label{eq:4.2}
\partial_t V+\sum_{j=1}^d \Phi_V^{-1}(V)A_j(\Phi(V))\Phi_V(V)\partial_{x_j}V=\frac{\Phi_V^{-1}(V)Q(\Phi(V))}{\epsilon}.
\end{equation}
\begin{theorem}
The structural stability condition holds true for the $U$-system (\ref{eq:4.1}) if and only if it is true for the $V$-system (\ref{eq:4.2}).
\end{theorem}

\begin{proof}
It suffices to prove the `only if' direction. For the $V$-system, the equilibrium manifold is obviously $\Phi^{-1}(\mathcal E)$.  For $V\in \Phi^{-1}(\mathcal E)$, because the Jacobian
$$
\frac{\partial [\Phi_V^{-1}(V)Q(\Phi(V))]}{\partial V}\Big|_{V\in \Phi^{-1}(\mathcal E)} =\Phi_V^{-1}(V)Q_U(\Phi(V))\Phi_V(V),
$$
Requirement (i) holds true with $n\times n$ invertible matrix $P(\Phi(V))\Phi_V(V)$. (ii) is obviously true with symmetrizer $\Phi_V^T(V)A_0(\Phi(V))\Phi_V(V)$,
and (iii) is true for
$$
\Phi_V^T(V)A_0\Phi_V(V)\Phi_V^{-1}(V)Q_U(\Phi(V))\Phi_V(V)=\Phi_V^T(V)A_0Q_U(\Phi(V))\Phi_V(V).
$$
This completes the proof.
\end{proof}

It is remarkable that the theorem relies crucially on requiring (i) and (iii) only on the equilibrium manifold; imposing them in the whole state space would not guarantee the intrinsic property.

\section{Quadrature-based moment methods}\label{sec:5}
\subsection{The moment hierarchy}
For clarity, we only consider the spatially one-dimensional BGK model (\ref{eq:3.1}). Define
\[
M_j=\int_{\R}\xi^j f\,d\xi,\qquad j=0,1,\ldots.
\]
Then
\[
M_0=\rho,\qquad M_1=\rho v,\qquad M_2=\rho(v^2+\theta)
\]
with $\theta=T$.
Writing $\nu=\epsilon^{-1}$, the hierarchy reads as
\begin{equation}\label{eq:5.1}
\partial_t M_j+\partial_x M_{j+1}=\nu[\rho\Delta_j(v,\theta)-M_j],
\end{equation}
where
\[
\Delta_j(v,\theta)=\int_{\R}\xi^j G_\theta(\xi;v)\,d\xi,\qquad
G_\theta(\xi;v)=\frac{1}{\sqrt{2\pi\theta}}\exp\!\left(-\frac{(\xi-v)^2}{2\theta}\right).
\]
The source in (\ref{eq:5.1}) vanishes for $j=0,1,2$. If only finitely many equations are retained, the final flux still contains an unknown higher moment. A closure prescribes that moment as a function of the retained ones.

\subsection{QMOM}
In QMOM (quadrature method of moments) \cite{Fox1}, the distribution function is approximated with a linear combination of $\delta$-functions with unknown weights $w_i$ and centers (nodes) $u_i$:
\begin{equation}\label{eq:5.2}
f(\xi)=\sum_{i=1}^N w_i\delta(\xi-u_i).
\end{equation}
\[
M_j=\sum_{i=1}^N w_i u_i^j,\qquad j=0,\ldots,2N-1,
\]
and the next moment is closed by
\[
\overline M_{2N}=\sum_{i=1}^N w_i u_i^{2N}.
\]
This produces a $2N$-component balance law. Its flux Jacobian $A=A(M_0, M_1, \cdots, M_{2N -1})$ has companion form, with final row given by the derivatives of $\overline M_{2N}$ \cite{Qian1}.

In \cite{Qian1} (and \cite{Cha1} for $N=2$), it was shown that the matrix $A$ is not diagonalizable. Thus, the QMOM system fails to be strongly hyperbolic. In particular, it does not possess a positive definite symmetrizer in Requirement (ii).

\subsection{EQMOM}
The Gaussian EQMOM (extended QMOM) replaces the $\delta$-functions in \eqref{eq:5.2} by kernels with a common positive variance \cite{Cha2}:
\begin{equation}\label{eq:5.4}
f(\xi)=\sum_{i=1}^N w_i G_{\sigma^2}(\xi;u_i),\qquad\sigma^2>0.
\end{equation}
There are now $2N+1$ parameters $W=(w_1,u_1,\ldots,w_N,u_N,\sigma^2), $
which are related to $M=(M_0,\ldots,M_{2N})^T$ by
\begin{equation}\label{eq:5.5}
M_j=\sum_{i=1}^N w_i\Delta_j(u_i,\sigma^2).
\end{equation}

It was shown in \cite{Qian1} that (\ref{eq:5.5}) defines an injective map $M=M(W)$ for $W$ in the regular parameter set where the nodes are distinct, and both the weights and variance are positive. Then the inverse map defines a closure through
$$
\overline M_{2N+1}=\sum_{i=1}^N w_i\Delta_{2N+1}(u_i,\sigma^2).
$$
Furthermore, it was proved in \cite{Qian1} that
the closure yields a strictly hyperbolic moment system and satisfies the structural stability condition.
In other words, the change from $\delta$-functions to Gaussian kernels is significant at the level of the evolution equations: it restores hyperbolicity and permits a compatible dissipative structure.

The structural-stability proof involves solving an overdetermined linear system of algebraic equations with solutions having positive components. The algebraic equations are an interesting consequence of the structural stability condition, as established in \cite{thesis, jde}. Details including equilibrium states can be found in \cite{Qian1}.

One caution delimits the conclusion. A singular limit $\sigma^2\to0$ can return the degenerate QMOM structure, so the result does not supply a uniform nondegeneracy statement as the kernel width vanishes.

In \cite{Qian2}, the Ansatz (\ref{eq:5.4}) is generalized to
$$
f(\xi)=\sum_{i=1}^N\frac{w_i}{\sigma}K\!\left(\frac{\xi-u_i}{\sigma}\right),
$$
where kernel $K=K(\xi)\geq0$ has finite moments
\[
m_j=\int_\R \xi^j K(\xi)\,d\xi,\qquad m_0=m_2=1,\quad m_1=0.
\]
For $N=2$ and even kernels, the strict hyperbolicity and structural stability condition are verified precisely for $m_4\in[3, 6)$ and $m_4\in[3, 5)$, respectively.
The Gaussian value $m_4=3$ lies in both admissible ranges. Remark that $5\leq m_4<6$ separates the strict hyperbolicity from the structural stability; namely,  the strict hyperbolicity therefore cannot replace a dissipativity check.

Finally, we mention that the structural stability analysis is also conducted in \cite{Qian3} for HyQMOM (Hyperbolic QMOM \cite{Fox2}).

\section{Other entropy conditions}\label{sec:6}
It is natural to ask whether the entropy conditions in \cite{cll} or \cite{ret, ret2}  can serve as a dissipativity criterion.
Yet the counterexamples in \cite{habi} show that, in general, this is not the case: the entropy conditions alone do not appear to suffice for adequate damping of the relaxing modes at equilibrium. We also note that the entropy framework does not directly apply to non-conservative moment closure systems \cite{grad,cai,di}. Moreover, the existence of an entropy is not necessary for a relaxation system to have a well-behaved zero-relaxation limit \cite{thesis,jde}.

The counterexamples are balance laws (of 3 equations)
$$
\partial_t\left(\begin{matrix}
u\\
w\\
z
\end{matrix}\right) + \partial_x\left(\begin{matrix}
f(u)\\
0\\
0
\end{matrix}\right) =\frac{1}{\epsilon}\left(\begin{matrix}
0\\
q_1(w, z)\\
q_2(w, z)
\end{matrix}\right)
$$
with a strictly convex entropy $\widetilde\eta=\widetilde\eta(u)$ for conservation law $u_t + f(u)_x=0$.
This system for $U=(u, w, z)^T$ clearly has a strictly convex entropy
\[
\eta(U)=\widetilde\eta(u)+w^2+z^2.
\]
In what follows, we write $q(w, z) = (q_1(w, z), q_2(w, z)), Q(U)=(0,q(w, z))^T$ and $\tau=t/\epsilon$. Note that $CQ(U) \equiv 0$ for $C=(1, 0, 0)$, meaning that the balance laws are among those considered in \cite{cll}.

\paragraph{Persistent oscillations under the entropy principle in \cite{ret, ret2}.}
Take $q(w,z)=(z,-w)$.
The entropy Hessian symmetrizes the transport part, and satisfies
\[
\eta_U(U)Q(U)\equiv0\le 0.
\]
Thus, the entropy principle in \cite[pp. 3]{ret} (see also \cite[pp. 37]{ret2}) is respected by the balance law. But the system allows a  solution satisfying
\[
w(\tau)+iz(\tau)=(w(0)+iz(0))e^{-i\tau}.
\]
Namely, the solution stays at its initial distance from equilibrium $(w, z) =(0, 0)$ and therefore does not decay to the equilibrium.

\paragraph{Arbitrarily slow decay under the entropy condition in \cite{cll}.}
Consider the source
\[
q(w,z)=(z-w^3,-w-z^3).
\]
We have
\[
\eta_U(U)Q(U)=-2(w^4+z^4)\le 0.
\]
The entropy production vanishes precisely at equilibrium, where the entropy gradient has only conserved components. Thus the entropy condition in \cite[Def.~2.1]{cll} is justified.

Let $\psi=\tfrac12(w^2+z^2)$. In the fast time $\tau=t/\epsilon$, we have
\[
\frac{d\psi}{d\tau}=-(w^4+z^4),\qquad
-4\psi^2\leq\frac{d\psi}{d\tau}\leq-2\psi^2,
\]
and therefore
\[
\frac{\psi_0}{1+4\psi_0\tau}\leq\psi(\tau)\leq\frac{\psi_0}{1+2\psi_0\tau},\qquad \psi_0=\psi(0)>0.
\]
Thus, the amplitude decays as the inverse square root of fast time.

Replacing the cubic in $q(w, z)$ by the corresponding odd power gives \cite{habi}
\[
q=(z-w^{2k+1},-w-z^{2k+1}), \qquad |(w(\tau), z(\tau))|
\sim\tau^{-1/(2k)}.
\]
Thus, the non-equilibrium variables decay to zero, but the decay can be arbitrarily slow (for
$k$ sufficiently large). This behavior appears to differ substantially from that of the kinetic equation \cite{decay}.

\section{Concluding remarks}\label{sec:7}
This article is based on talks the author delivered in the past years. A central message is that reduced models of kinetic equations should inherit the dissipation property of the original kinetic equation characterized by the H-theorem, just as symplectic schemes inherit the symplectic structure of Hamiltonian systems, AP or AC methods inherit the asymptotic properties of multi-scale problems, positivity-preserving schemes inherit the nonnegativity of density and temperature in compressible fluid equations, the BGK model inherits the conservation and dissipation properties of the Boltzmann equation, and so on.

How, then, can one determine whether an approximate model of a kinetic equation inherits the dissipation property of the original equation? This paper advocates using the structural stability condition introduced in 1992 for hyperbolic relaxation systems as a criterion, and illustrates it with quadrature-based moment models. It is also shown, via counterexamples, that two well-known entropy conditions in the literature seem unable to serve as such a criterion. In addition, the structural stability condition is shown to be intrinsic to relaxation systems, being invariant under diffeomorphisms.

A question worth investigating is whether the moment-closure systems in \cite{ret,ret2} satisfy the structural stability condition.


\begin{thebibliography}{99}

\bibitem{grad}
H. Grad, On the kinetic theory of rarefied gases, Comm. Pure Appl. Math. 2 (1949), 331--407. doi:\nolinkurl{10.1002/cpa.3160020403}.

\bibitem{r3}
C. D. Levermore, Moment closure hierarchies for kinetic theories, J. Statist. Phys. 83 (1996), 1021--1065. doi:\nolinkurl{10.1007/BF02179552}.

\bibitem{cai}
Z. Cai, Y. Fan, and R. Li, Globally hyperbolic regularization of Grad's moment system, Comm. Pure Appl. Math. 67 (2014), 464--518. doi:\nolinkurl{10.1002/cpa.21472}.

\bibitem{r1}
G. M. Kremer, An Introduction to the Boltzmann Equation and Transport Processes in Gases, Springer, Berlin, 2010. doi:\nolinkurl{10.1007/978-3-642-11696-4}.

\bibitem{FK}
K. Feng and M. Qin, Symplectic Geometric Algorithms for Hamiltonian Systems,
Springer, Heidelberg, 2010.

\bibitem{r6}
E. Hairer, C. Lubich, and G. Wanner, Geometric Numerical Integration: Structure-Preserving Algorithms for Ordinary Differential Equations, 2nd ed., Springer Series in Computational Mathematics, vol. 31, Springer, Berlin, 2006. doi:\nolinkurl{10.1007/3-540-30666-8}.

\bibitem{ap}
S. Jin,
Asymptotic-preserving schemes for multiscale physical problems, Acta Numer. 31 (2022), 415--489.

\bibitem{ac}
X. Tian and Q. Du, Asymptotically compatible schemes and applications to robust discretization of nonlocal models, SIAM J. Numer. Anal. 52 (2014), 1641--1665. doi:\nolinkurl{10.1137/130942644}.

\bibitem{r9}
X. Zhang and C.-W. Shu, On positivity-preserving high order discontinuous Galerkin schemes for compressible Euler equations on rectangular meshes, J. Comput. Phys. 229 (2010), 8918--8934. doi:\nolinkurl{10.1016/j.jcp.2010.08.016}.

\bibitem{bgk}
P. L. Bhatnagar, E. P. Gross, and M. Krook, A model for collision processes in gases. I. Small amplitude processes in charged and neutral one-component systems, Phys. Rev. 94 (1954), 511--525. doi:\nolinkurl{10.1103/PhysRev.94.511}.

\bibitem{r11}
R. Gatignol, Th\'eorie cin\'etique des gaz \`a r\'epartition discr\`ete de vitesses, Lecture Notes in Physics, vol. 36, Springer, Berlin--Heidelberg, 1975.

\bibitem{r13}
L. Mieussens, Discrete velocity model and implicit scheme for the BGK equation of rarefied gas dynamics, Math. Models Methods Appl. Sci. 10 (2000), 1121--1149. doi:\nolinkurl{10.1142/S0218202500000562}.


\bibitem{thesis}
W.-A. Yong, Singular Perturbations of First-order Hyperbolic Systems, Ph.D. dissertation, Heidelberg University, 1992.

\bibitem{proceedings}
W.-A. Yong, Singular perturbations of first-order hyperbolic systems, in Nonlinear Hyperbolic Problems: Theoretical, Applied and Computational Aspects, Proceedings of the Fourth International Conference (Taormina, 1992), Notes on Numerical Fluid Mechanics, vol. 43, Vieweg, 1993, 597--604.

\bibitem{jde}
W.-A. Yong, Singular perturbations of first-order hyperbolic systems with stiff source terms, J. Differential Equations 155 (1999), 89--132. doi:\nolinkurl{10.1006/jdeq.1998.3584}.

\bibitem{interesting}
W.-A. Yong, An interesting class of partial differential equations, J. Math. Phys. 49 (2008), 033503. doi:\nolinkurl{10.1063/1.2884710}.

\bibitem{r18}
W. Zhao, Strictly convex entropy and entropy stable schemes for reactive Euler equations, Math. Comp. 91 (2022), 735--760. doi:\nolinkurl{10.1090/mcom/3721}.

\bibitem{r19}
M. Sun, H. Zuo, W. Zhao, and P. Lin, Stability analysis and structure preserving schemes for the reactive Euler equations with a new equation of state, Commun. Comput. Phys. 39 (2026), 1589--1619. doi:\nolinkurl{10.4208/cicp.OA-2024-0175}

\bibitem{di}
Y. Di, Y. Fan, R. Li, and L. Zheng, Linear stability of hyperbolic moment models for Boltzmann equation, Numer. Math. Theory Methods Appl. 10 (2017), 255--277. doi:\nolinkurl{10.4208/nmtma.2017.s04}.

\bibitem{cll}
G.-Q. Chen, C. D. Levermore, and T.-P. Liu, Hyperbolic conservation laws with stiff relaxation terms and entropy, Comm. Pure Appl. Math. 47 (1994), 787--830. doi:\nolinkurl{10.1002/cpa.3160470602}.

\bibitem{ret}
I. M\"uller and T. Ruggeri, Rational Extended Thermodynamics, 2nd ed., Springer, 1998. doi:\nolinkurl{10.1007/978-1-4612-2210-1}.

\bibitem{ret2}
T. Ruggeri and M. Sugiyama, Rational Extended Thermodynamics beyond
the Monatomic Gas, Springer, 2015.

\bibitem{habi}
W.-A. Yong, Entropy and Global Solutions for Hyperbolic Systems of Balance Laws, Habilitationsschrift, Heidelberg University, 2005.

\bibitem{decay}
R. Duan and R. M. Strain, Optimal large-time behavior of the Vlasov-Maxwell-Boltzmann system in the whole space, Comm. Pure Appl. Math. 64 (2011), 1497--1546.

\bibitem{Tikhonov}
A. N. Tikhonov, Systems of differential equations containing small parameters in the derivatives, Matematicheskii Sbornik, 31(73) (1952), 575--586.

\bibitem{Friedrichs}
K. O. Friedrichs, Symmetric hyperbolic linear differential equations, Comm. Pure Appl. Math. 7, no. 2 (1954): 345--392. https://doi.org/10.1002/cpa.3160070206.

\bibitem{global}
W.-A. Yong, Entropy and global existence for hyperbolic balance laws, Arch. Rational Mech. Anal. {\bf 172} (2004), 247--266.

\bibitem{Fox1}
D. L. Marchisio and R. O. Fox, Computational Models for Polydisperse Particulate and Multiphase Systems, Cambridge University Press, Cambridge, UK, 2013, https://doi.org/10.1017/CBO9781139016599.

\bibitem{Qian1}
Q. Huang, S. Li, and W.-A. Yong, Stability analysis of quadrature-based moment methods for kinetic equations, SIAM J. Appl. Math. 80 (2020), 206--231. doi:\nolinkurl{10.1137/18M1231845}.

\bibitem{Cha1}
C. Chalons, D. Kah, and M. Massot, Beyond pressureless gas dynamics: Quadrature-based velocity moment models, Commun. Math. Sci. 10 (2012), pp. 1241--1272, https://doi.org/10.4310/CMS.2012.v10.n4.a11.

\bibitem{Cha2}
C. Chalons, R. O. Fox, F. Laurent, M. Massot, and A. Vi\'e, Multivariate Gaussian extended quadrature method of moments for turbulent disperse multiphase flow, Multiscale Model. Simul. 15 (2017), pp. 1553--1583, https://doi.org/10.1137/16M109209X.

\bibitem{Qian2}
R. Zhang, Q. Huang, and W.-A. Yong, Stability analysis of an extended quadrature method of moments for kinetic equations, SIAM J. Math. Anal. 56 (2024), 4687--4711. doi:\nolinkurl{10.1137/23M157911X}.

\bibitem{Qian3}
R. Zhang, Y. Chen, Q. Huang, and W.-A. Yong, Dissipativeness of the hyperbolic quadrature method of moments for kinetic equations, J. Stat. Phys. 193 (2026), article 146. doi:\nolinkurl{10.1007/s10955-026-03706-y}.

\bibitem{Fox2}
R. O. Fox and F. Laurent, Hyperbolic quadrature method of moments for the one-dimensional kinetic equation, SIAM J. Appl. Math. 82 (2022), 750--771.

\end{thebibliography}
\end{document}